\documentclass[twocolumn,amsthm,nameyear]{autart}

\usepackage{amsmath,amssymb}
\usepackage[round,authoryear,longnamesfirst,sort]{natbib}
\usepackage{booktabs}
\usepackage{array}
\usepackage{graphicx}
\usepackage{needspace}

\newtheorem{definition}{Definition}
\newtheorem{assumption}{Assumption}
\newtheorem{lemma}{Lemma}
\newtheorem{theorem}{Theorem}
\newtheorem{proposition}{Proposition}
\newtheorem{corollary}{Corollary}
\newtheorem{remark}{Remark}

\runtitle{Selective Confidentiality Certificates for Causal Public-Information Stealth Attacks}
\runauthor{Hyuntae Kim}
\makeatletter
\let\ps@copyright\ps@plain
\makeatother

\begin{document}

\begin{frontmatter}

\title{Selective Confidentiality Certificates for Causal Public-Information Stealth Attacks}

\author[Oxford]{Hyuntae Kim}
\ead{hyuntae.kim@eng.ox.ac.uk}
\address[Oxford]{Department of Engineering Science, University of Oxford, Oxford, UK}

\begin{abstract}
{We study which network-visible values must remain confidential to prevent identification of prescribed attack-consistency targets at their deadlines in monitored linear closed loops. A leakage-complete transcript records released measurements, commands, branch variables, logs, and diagnostics; a protected/plaintext controller split preserves nominal behavior. For affine finite-horizon constraints, action-conditioned histories remove known past-injection effects. Under unrestricted affine coordinates, classical functional observability identifies the target exactly when the target row space lies in the public observation row space. Noncontainment yields indistinguishable states requiring different targets, excluding uniform exact causal implementation over their consistency class. Rank tests, bounded-ambiguity margins, and witness synthesis guide protection design. A dynamic case study evaluates absolute matching, deviations from paired attack-free runs, noise sensitivity, and protection costs.}
\end{abstract}


\end{frontmatter}

\section{Introduction}
\label{sec:intro}

{Stealthy attacks manipulate measurements or commands while evading a specified detector \citep{Fawzi2014,Mo2010,Pasqualetti2013,Smith2011,Teixeira2015}. Detection and resilient control use redundancy and residual structure \citep{Giraldo2018,Shoukry2017}; confidentiality complements them by restricting public access to selected values \citep{Schlueter2023,SchulzeDarup2021}. Here exact residual cancellation or trajectory consistency specifies the selected family's requirement; covert compensation is one mechanism with such equations.}

{A protected measurement may be inferred from a later command or log. Which transcript values should be protected so that each included target-bearing family has an undisclosed target at a required deadline?}

{The protected/plaintext split preserves nominal behavior; the transcript records all declared releases. Removing known past-injection effects gives action-conditioned histories. Under a deterministic policy, identical histories yield identical decisions even when compatible states require different targets.}

{Classical functional observability tests target identification \citep{Montanari2022}. State-coordinate blocking protects functional privacy \citep{Zhang2023,Zhang2026}; here protection selects fixed transcript groups for prescribed deadlines. Controller-state reconstruction also uses control-input observations \citep{Breukelman2024}. Opacity requires a nonsecret alternative with the same observation \citep{John2022}; undetectability and security indices concern hidden directions and channel support \citep{Pasqualetti2013,Milosevic2020,Gracy2021}. Integrity-based sensor protection restricts writable channels, which remain fixed here. These distinctions separate disclosure, causal realization, and impact.}

{We formulate minimum-cost confidentiality design using stage-specific transcripts, protection groups shared across deadlines, and fixed manipulation permissions. Functional observability and implicit hitting sets select protection leaving at least one required target undisclosed per included target-bearing family. Exact rank tests and globally optimal master solves certify minimum cost on successful termination.}

\section{Model and Leakage-Complete Protection}
\label{sec:model}

\subsection{Monitored closed loop}

{$\mathbb R$ is the real field, $T$ the terminal horizon, and $\top$ transpose. For $0\le k\le T$, write $0{:}k=\{0,\ldots,k\}$, $v^k=\operatorname{col}(v_0,\ldots,v_k)$, and $v_{0{:}k}=(v_0,\ldots,v_k)$; $\operatorname{col}$ vertically stacks vectors or matrices with a common column dimension. The operators $\ker$, $\operatorname{im}$, $\operatorname{row}$, $\operatorname{rank}$, and $\operatorname{span}$ have their standard meanings. Vector norms are Euclidean; matrix norms are induced 2-norms.}

For a vector $x$ and a set $Y$, $\operatorname{dist}(x,Y):=\inf_{y\in Y}\|x-y\|_2$. For a matrix $M$ and a subspace $\mathcal V$, $M\mathcal V:=\{Mv:v\in\mathcal V\}$. {$X\succeq0$ denotes symmetric positive semidefiniteness, $I$ the identity, and $\sigma_{\max}(M)$ the largest singular value (zero for an empty-row or empty-column map).}

{For output times $k=0,\ldots,T$ and transitions $k<T$, let $\chi_k\in\mathbb R^{n_\chi}$ collect the plant, controller, observer, detector, and branch states needed to predict the loop; $n_\chi$ is its dimension.}
{Algebraic initialization constraints are eliminated before forming the maps; the exact row-space results use independent coordinates $\chi_0\in\mathbb R^{n_\chi}$.}

{For a known exogenous signal $d_k$ and compatible known matrices, the attack-free loop satisfies}
\begin{align}
    \chi_{k+1}&=A_{\rm cl}\chi_k+B_d d_k,\quad k=0,\ldots,T-1, \label{eq:nominal_dyn}\\
    s_k&=C_s\chi_k+D_s d_k\in\mathbb{R}^{p_s}, \label{eq:comm_signal}\\
    r_k&=C_r\chi_k+D_r d_k,\notag\\
    z_k&=C_z\chi_k+D_z d_k. \label{eq:res_impact}
\end{align}
Here $s_k$ is the network-visible semantic vector {with $p_s$ coordinates}, $r_k$ is the monitored residual, and $z_k$ is the impact output. {Leakage completeness means listing every declared network-visible measurement, command, branch state, log, or diagnostic at release.}

Let $\mathcal S:=\{1,\ldots,p_s\}$ be the set of {semantic coordinates}. A confidentiality pattern is $\mathcal E\subseteq\mathcal S$, and the public set is $\mathcal P:=\mathcal S\setminus\mathcal E$. Let $\Pi_{\mathcal P}$ select the components indexed by $\mathcal P$.

\begin{assumption}[Trusted local domain]
\label{ass:network}
{The plant, sensor endpoints, controller and detector execution, and actuator endpoints are trusted, and cryptographic keys remain uncompromised.} {Membership in $\mathcal E$ removes direct public observation rows for the corresponding semantic coordinate; other public rows may still disclose that value. For cross-pattern monotonicity and synthesis, the closed-loop and semantic realizations, integrity permissions, release times, and target maps are fixed. Declared affine side information is included in $s_k$; additional nonlinear leakage requires a different model.}
\end{assumption}

\begin{remark}[Implementation convention]
{Confidentiality removes semantic observation rows from the declared public transcript; integrity removes manipulation directions. A public authenticated channel remains visible but is not attackable. Individual rows may represent packet fields or logs, while protection groups may represent complete packets. The certificate applies when the protocol transcript and permitted writes realize these observation and manipulation assumptions.}
\end{remark}

\subsection{Protected/plaintext controller split}

{Consider a linear controller with state $x_{c,k}$, measured input $y_k$, command $u_k$, and known matrices $A_c,B_c,C_c,D_c$:}
\begin{align}
    x_{c,k+1}&=A_cx_{c,k}+B_cy_k, &
    u_k&=C_cx_{c,k}+D_cy_k,
    \label{eq:controller}
\end{align}
where $y_k=\operatorname{col}(y_{e,k},y_{p,k})$, $y_{e,k}$ denotes protected inputs, and $y_{p,k}$ denotes public/plaintext inputs. Partition $B_c=[B_e\;B_p]$ and $D_c=[D_e\;D_p]$. The branch realization {has protected/plaintext states $x_{e,k},x_{p,k}$ and command contributions $u_{e,k},u_{p,k}$:}
\begin{align}
    x_{e,k+1}&=A_cx_{e,k}+B_e y_{e,k}, &
    u_{e,k}&=C_cx_{e,k}+D_e y_{e,k},\notag\\
    x_{p,k+1}&=A_cx_{p,k}+B_p y_{p,k}, &
    u_{p,k}&=C_cx_{p,k}+D_p y_{p,k},
    \label{eq:split_controller}
\end{align}
with $u_k=u_{e,k}+u_{p,k}$ and $x_{c,0}=x_{e,0}+x_{p,0}$.

\begin{lemma}[Exact split of a linear controller]
\label{lem:split}
For every input sequence $y_{0{:}T}$ and every initialization satisfying $x_{c,0}=x_{e,0}+x_{p,0}$, the split realization \eqref{eq:split_controller} satisfies $x_{c,k}=x_{e,k}+x_{p,k}$ {and} $u_k=u_{e,k}+u_{p,k}$ for all $k=0,\ldots,T$; hence it is input-output equivalent to \eqref{eq:controller}.
\end{lemma}

\begin{proof}
{Adding branch recursions gives the original state recursion. The initial sum condition propagates by induction; adding branch outputs gives the command identity.}
\end{proof}

{A public combined command $u_k$ remains in $s_k$, including contributions from protected branches. Nominal equivalence need not imply equal public information; changed branch realizations or logs require a new semantic model.}

\section{Affine Attack Families and Public Information}
\label{sec:families}

\subsection{Affine finite-horizon families}

{An attack family $\mathfrak C$ specifies manipulation channels and their lifted stealth, consistency, and impact effects. Under $\mathcal E$, let $a_k\in\mathbb R^{m_{a,k}}$ be its decision and $a^k=\operatorname{col}(a_0,\ldots,a_k)$, with terminal prefix $a^{0:T}$. Dimensions depend on time, family, and write permissions; unambiguous subscripts are suppressed.}

\begin{assumption}[Affine finite-horizon family]
\label{ass:affine}
For each $\mathfrak C$, $\mathcal E$, and prefix $k\in\{0,\ldots,T\}$, there exist a pattern-dependent prefix matrix $\mathcal R_{\mathfrak C,\mathcal E}^{k}$ and, in the fixed-target case, a pattern-independent target matrix $B_{\mathfrak C}^{k}$ {and a known target offset $c_{\mathfrak C,\mathcal E}^k$} such that the stealth or consistency defect over $0{:}k$ is
\begin{equation}
    \psi_{\mathfrak C}^{k}=\mathcal R_{\mathfrak C,\mathcal E}^{k}a^k-B_{\mathfrak C}^{k}\chi_0{-c_{\mathfrak C,\mathcal E}^k}.
    \label{eq:stealth_consistency_prefix}
\end{equation}
{A pattern-dependent target uses $B_{\mathfrak C,\mathcal E}^{k}$ in fixed-pattern results; monotonicity and synthesis compare fixed target maps.}
{If $d_{\mathfrak C,k}$ is the number of defect coordinates, then $\mathcal R_{\mathfrak C,\mathcal E}^{k}\in\mathbb R^{d_{\mathfrak C,k}\times\sum_{j=0}^k m_{a,j}}$, $B_{\mathfrak C}^{k}\in\mathbb R^{d_{\mathfrak C,k}\times n_\chi}$, and $c_{\mathfrak C,\mathcal E}^k\in\mathbb R^{d_{\mathfrak C,k}}$. The homogeneous case has $c_{\mathfrak C,\mathcal E}^k=0$.} The exact prefix equations are satisfied when $\psi_{\mathfrak C}^{k}=0$. {For $d_z$ terminal impact coordinates, $\mathcal Z_{\mathfrak C,\mathcal E}^{T}$ has size $d_z\times\sum_{j=0}^T m_{a,j}$ and $L_{\mathfrak C}^{T}$ has size $d_z\times n_\chi$. The impact deviation} {from a declared reference, with shared known terms removed by that reference,} is
\begin{equation}
    \zeta_z^T=\mathcal Z_{\mathfrak C,\mathcal E}^{T}a^{0:T}+L_{\mathfrak C}^{T}\chi_0.
    \label{eq:impact_terminal}
\end{equation}
{For $j<k$, retaining defect rows through $j$ and action columns through $a^j$ in $\mathcal R_{\mathfrak C,\mathcal E}^k$ gives $\mathcal R_{\mathfrak C,\mathcal E}^j$; those rows have zero coefficients on later actions. The same row truncation gives $B_{\mathfrak C}^j$ (or $B_{\mathfrak C,\mathcal E}^j$) and $c_{\mathfrak C,\mathcal E}^j$. Integrity restrictions delete attack columns.}
\end{assumption}

{Define $b_{\mathfrak C}^k(\xi):=B_{\mathfrak C}^k\xi$ for $\xi\in\mathbb R^{n_\chi}$; the realized full target is $b_{\mathfrak C}^k(\chi_0)+c_{\mathfrak C,\mathcal E}^k$. Targets include observer-error histories for false-data injection (FDI), current replay windows, nominal covert-compensation responses, and private detector offsets. Homogeneous residual-null attacks have no unknown target and need a direction test.}

{Assumption~\ref{ass:affine} covers lifted linear cancellation and fixed affine replay/compensation under known sampling. In contrast, \citet{Chen2025} introduce sampling-and-holding asynchrony. Nonlinear detectors, saturation, or uncertain sampling require an extended model.}

\subsection{Action-conditioned public prefixes}

{With one decision per sample, the adversary observes public values before applying $a_k$. Let $\Pi_{\mathcal P}^{0:k}$ retain public rows through $k$, set $d^k=\operatorname{col}(d_0,\ldots,d_k)$, and use known liftings $H_\chi^k,H_{a,\mathfrak C,\mathcal E}^k,H_d^k$ and offset $h_0^k$:}
\begin{align}
 \mathcal O_{\mathcal E}^{k}&:=\Pi_{\mathcal P}^{0:k}H_\chi^k,\notag\\
 G_{\mathfrak C,\mathcal E}^{k}&:=\Pi_{\mathcal P}^{0:k}H_{a,\mathfrak C,\mathcal E}^k{,\quad k\ge1},\notag\\
 \gamma_{\mathcal E}^{k}&:=\Pi_{\mathcal P}^{0:k}(H_d^kd^k+h_0^k).
 \label{eq:public_lifting_parts}
\end{align}
{The initial public history $h^0$ and its reduced form $\bar h^0$ satisfy}
{\begin{equation}
 h^0=\mathcal O_{\mathcal E}^0\chi_0+\gamma_{\mathcal E}^0,
 \qquad\bar h^0=h^0.\label{eq:base_public}
\end{equation}}
{For $k\ge1$, the raw and action-conditioned histories satisfy}
\begin{align}
 h^k&=\mathcal O_{\mathcal E}^{k}\chi_0+G_{\mathfrak C,\mathcal E}^{k}a^{k-1}+\gamma_{\mathcal E}^{k},\label{eq:action_public_prefix}\\
 \bar h^k&:=h^k-G_{\mathfrak C,\mathcal E}^{k}a^{k-1}
 =\mathcal O_{\mathcal E}^{k}\chi_0+\gamma_{\mathcal E}^{k}.
 \label{eq:reduced_public_prefix}
\end{align}
{Known actions determine the subtraction, following the purified-output construction of \citet{BenTal2006}. Earlier histories, state maps, and offsets retain earlier rows; $G_{\mathfrak C,\mathcal E}^k$ also retains earlier-action columns. Cross-pattern comparison fixes the full lifting.}

{For mixed attacks, let $a_k^y\in\mathbb R^{m_{y,k}}$ and $a_k^u\in\mathbb R^{m_{u,k}}$ be sensor and actuator injections, with $a_k=\operatorname{col}(a_k^y,a_k^u)$, so that $m_{a,k}=m_{y,k}+m_{u,k}$. The decision order is $(0,y)\prec(0,u)\prec(1,y)\prec(1,u)\prec\cdots$. For $k\ge1$, define the earlier-action vectors}
{\begin{align}
 a_{<k,y}&=\operatorname{col}(a_0^y,a_0^u,\ldots,a_{k-1}^y,a_{k-1}^u),\notag\\
 a_{<k,u}&=\operatorname{col}(a_{<k,y},a_k^y),\qquad a_{<0,u}=a_0^y.\label{eq:stage_actions}
\end{align}}
{At stage $\sigma\in\{y,u\}$, $h^{k,\sigma}\in\mathbb R^{q_{k,\sigma}}$ stacks the $q_{k,\sigma}$ observations already released, once each. Except at $(0,y)$, the state and action maps each have $q_{k,\sigma}$ rows, with $n_\chi$ and $\dim a_{<k,\sigma}$ columns, respectively:}
{\begin{equation}
 h^{k,\sigma}=\mathcal O_{\mathcal E}^{k,\sigma}\chi_0+
 G_{\mathfrak C,\mathcal E}^{k,\sigma}a_{<k,\sigma}
 +\gamma_{\mathcal E}^{k,\sigma}.\label{eq:stage_history}
\end{equation}}
{Here $\gamma_{\mathcal E}^{k,\sigma}\in\mathbb R^{q_{k,\sigma}}$. At $(0,y)$, let $\Pi_{\mathcal P}^{0,y}$ select public rows released before the time-zero sensor decision and define $\mathcal O_{\mathcal E}^{0,y}:=\Pi_{\mathcal P}^{0,y}H_\chi^0$, $\gamma_{\mathcal E}^{0,y}:=\Pi_{\mathcal P}^{0,y}(H_d^0d^0+h_0^0)$, $h^{0,y}:=\mathcal O_{\mathcal E}^{0,y}\chi_0+\gamma_{\mathcal E}^{0,y}$, and $\bar h^{0,y}:=h^{0,y}$. These rows exclude the current command and contain no action term.}

{At later events, $\bar h^{k,\sigma}:=h^{k,\sigma}-G_{\mathfrak C,\mathcal E}^{k,\sigma}a_{<k,\sigma}$. Sensor histories exclude the current command, whereas actuator histories include released commands. At event $(k,\sigma)$, retain the defect and target rows whose decision deadlines are no later than that event, the observation rows released by then, and the columns of actions already available; maps and consistency classes carry the same stage superscript.}

\begin{definition}[Public consistency and ambiguity]
\label{def:prefix_consistency}
For a reduced prefix $\bar h^k$, define
\begin{equation}
    \mathcal X_{\mathcal E}^{k}(\bar h^k):=
    \{\xi\in\mathbb{R}^{n_\chi}:\bar h^k=\mathcal O_{\mathcal E}^{k}\xi+\gamma_{\mathcal E}^{k}\}.
\end{equation}
If this set is nonempty and $\chi_\star^k\in\mathcal X_{\mathcal E}^{k}(\bar h^k)$ is any representative, then $\mathcal X_{\mathcal E}^{k}(\bar h^k)=\chi_\star^k+\mathcal N_{\mathcal E}^{k}$, {where} $\mathcal N_{\mathcal E}^{k}:=\operatorname{ker}\mathcal O_{\mathcal E}^{k}$ is the public ambiguity at prefix $k$.
\end{definition}

\begin{definition}[Causal public-information policy]
\label{def:causal_public}
For fixed $(\mathfrak C,\mathcal E)$, a {deterministic} causal public-information policy is a sequence
\begin{equation}
    {a_0=\alpha_0(\bar h^0),\qquad}
    a_k=\alpha_k(\bar h^k,a^{k-1}){,\quad k\ge1.}
\end{equation}
Here $a^k$ is the prefix generated recursively by the maps $\alpha_0,\ldots,\alpha_k$.

{Each $\alpha_k$ takes values in $\mathbb R^{m_{a,k}}$. In the mixed case, define $m_{\sigma,k}:=m_{y,k}$ for $\sigma=y$ and $m_{\sigma,k}:=m_{u,k}$ for $\sigma=u$, and write $a_k^\sigma=\alpha_k^\sigma(\bar h^{k,\sigma},a_{<k,\sigma})\in\mathbb R^{m_{\sigma,k}}$ for $\sigma\in\{y,u\}$, except that $a_0^y=\alpha_0^y(\bar h^{0,y})$.} For a nonempty class $\mathcal X_{\mathcal E}^{k}(\bar h^k)$, the policy guarantees exact public implementation of \eqref{eq:stealth_consistency_prefix} over that class at prefix $k$ if, for every $\xi\in\mathcal X_{\mathcal E}^{k}(\bar h^k)$,
\begin{equation}
    \mathcal R_{\mathfrak C,\mathcal E}^{k}a^k=B_{\mathfrak C}^{k}\xi{+c_{\mathfrak C,\mathcal E}^k}.
    \label{eq:causal_stealth}
\end{equation}
For a given threshold $\rho{>0}$ and a nonempty terminal class
$\mathcal X_{\mathcal E}^{T}(\bar h^T)$, the generated terminal prefix is
$\rho$-harmful over that class if
\begin{equation}
    \|\mathcal Z_{\mathfrak C,\mathcal E}^{T}a^{0:T}+L_{\mathfrak C}^{T}\xi\|_2\ge\rho,
    \quad \forall\xi\in\mathcal X_{\mathcal E}^{T}(\bar h^T).
\end{equation}
\end{definition}

{\emph{Dependent initial coordinates.} At a fixed prefix, write $\tilde\chi_0=\bar\chi+V\vartheta\in\mathbb R^{n_{\rm amb}}$, with known $\bar\chi$, $q$ independent coordinates $\vartheta\in\mathbb R^q$, and full-column-rank $V\in\mathbb R^{n_{\rm amb}\times q}$; $n_{\rm amb}$ is the ambient dimension. Ambient maps $\widetilde O,\widetilde B$ and offsets $\tilde\gamma,\tilde c$ reduce to $\widetilde OV,\widetilde BV$ and $\tilde\gamma+\widetilde O\bar\chi,\tilde c+\widetilde B\bar\chi$. Table~\ref{tab:notation} summarizes the notation defined in Sections~2--3.}

\begin{table}[htbp]
\caption{{Principal notation.}}
\label{tab:notation}
\centering\footnotesize
{\begin{tabular}{@{}p{.37\columnwidth}p{.55\columnwidth}@{}}
\toprule
Symbol & Meaning\\\midrule
$\chi_k,s_k,r_k,z_k$ & Augmented state, semantic vector, residual, impact\\
$\mathcal S,\mathcal E,\mathcal P$ & Semantic-coordinate set; protected/public subsets\\
$a^k,h^k,\bar h^k$ & Action, raw-public, and reduced-public prefixes\\
$\mathcal O_{\mathcal E}^k,G_{\mathfrak C,\mathcal E}^k,\gamma_{\mathcal E}^k$ & State map, past-action map, known offset\\
$B_{\mathfrak C}^k,c_{\mathfrak C,\mathcal E}^k,\mathcal R_{\mathfrak C,\mathcal E}^k$ & Target map, known offset, action map\\
$\mathcal X_{\mathcal E}^k,\mathcal N_{\mathcal E}^k$ & Consistency class and ambiguity kernel\\
$(k,y),(k,u)$ & Sensor and actuator decision stages\\
\bottomrule\end{tabular}}
\end{table}

\section{Disclosure Certificates}
\label{sec:disclosure}

\subsection{Prefix disclosure certificate}

We say that the {target function $b_{\mathfrak C}^{k}(\cdot)$} is publicly disclosed at prefix $k$ under $\mathcal E$ if {its value is identical} for all $\xi$ in every nonempty public consistency class $\mathcal X_{\mathcal E}^{k}(\bar h^k)$.

{The functional-observability criterion \citep{Montanari2022} tests target identification at its decision deadline.}

\begin{theorem}[Prefix disclosure certificate]
\label{thm:global_exclusion}
Fix $\mathcal E$, $\mathfrak C$, and a prefix $k\in\{0,\ldots,T\}$. Consider any nonempty public consistency class $\mathcal X_{\mathcal E}^{k}(\bar h^k)$. If
\begin{equation}
    B_{\mathfrak C}^{k}\mathcal N_{\mathcal E}^{k}\neq\{0\},
    \label{eq:global_exclusion_condition}
\end{equation}
then, for any causal public-information policy, there exist two initial augmented states in this class for which the attack prefix generated from that common public history cannot satisfy \eqref{eq:causal_stealth} for both. Moreover, {the target function $b_{\mathfrak C}^{k}(\cdot)$} is publicly disclosed at prefix $k$ under $\mathcal E$ if and only if
\begin{equation}
    \operatorname{row}(B_{\mathfrak C}^{k})\subseteq\operatorname{row}(\mathcal O_{\mathcal E}^{k}),
    \label{eq:row_condition}
\end{equation}
and the disclosure-exclusion condition is $\operatorname{row}(B_{\mathfrak C}^{k})\nsubseteq\operatorname{row}(\mathcal O_{\mathcal E}^{k})$.
\end{theorem}

\begin{proof}
Choose $n\in\mathcal N_{\mathcal E}^{k}$ with $B_{\mathfrak C}^{k}n\neq0$ and a representative $\chi_\star^k\in\mathcal X_{\mathcal E}^{k}(\bar h^k)$. Set $\xi_1=\chi_\star^k$ and $\xi_2=\chi_\star^k+n$. Prefix compatibility of $\mathcal O_{\mathcal E}^{j}$, $j\le k$, implies that the two initial augmented states generate the same reduced public prefixes up to time $k$.

{Induction shows that identical prefixes yield identical decisions $a_0,\ldots,a_k$, hence the same $a^k$, under both states.} Exact implementation would require the same vector $\mathcal R_{\mathfrak C,\mathcal E}^{k}a^k{-c_{\mathfrak C,\mathcal E}^k}$ to equal both $B_{\mathfrak C}^{k}\xi_1$ and $B_{\mathfrak C}^{k}\xi_2$, which are different.

Finally, with $B=B_{\mathfrak C}^{k}$ and $O=\mathcal O_{\mathcal E}^{k}$, the identity $B\operatorname{ker} O=\{0\}$ holds if and only if $\operatorname{ker} O\subseteq\operatorname{ker} B$, which is equivalent to $\operatorname{row}(B)\subseteq\operatorname{row}(O)$.
\end{proof}

{Under unrestricted affine coordinates, the test depends only on the maps. Noncontainment excludes uniform matching, not success at the realized state. Known offsets cancel in target differences; causal realization and impact \eqref{eq:impact_terminal} require separate checks.}

{For a nonempty restricted prior $\mathcal X_0\subseteq\mathbb R^{n_\chi}$, let $\mathcal X_0-\mathcal X_0:=\{\xi_1-\xi_2:\xi_1,\xi_2\in\mathcal X_0\}$. Constancy on every nonempty intersection $\mathcal X_0\cap\mathcal X_{\mathcal E}^k(\bar h^k)$ is equivalent to}
{\begin{equation}
 B_{\mathfrak C}^k\bigl((\mathcal X_0-\mathcal X_0)\cap\ker\mathcal O_{\mathcal E}^k\bigr)=\{0\}.
 \label{eq:general_prior}
\end{equation}}
{The intersection gives admissible differences with identical observations.}

{Target nondisclosure is distinct from initial-state opacity, which requires a nonsecret alternative for each secret state \citep{John2022}. For $x=(x_1,x_2)$, public $x_1$ reveals membership in $\{x_1>0\}$ although the full-state target $x$ remains ambiguous because $x_2$ is unobserved.}

\subsection{Rank tests and monotonicity}

{For matrices $O,B$ with the same column count and a basis matrix $N_O$ of $\ker O$ (possibly zero-column),}
\begin{align}
    \operatorname{row}(B)\subseteq\operatorname{row}(O)
    &\Longleftrightarrow
    \operatorname{rank}\!\begin{bmatrix}O\\B\end{bmatrix}=\operatorname{rank}(O),\notag\\
    \operatorname{row}(B)\subseteq\operatorname{row}(O)
    &\Longleftrightarrow BN_O=0,
    \label{eq:rank_null_test}
\end{align}
Thus a prefix certificate may be reported by the rank surplus
\begin{equation}
\begin{split}
    \Delta_{\mathfrak C}^k(\mathcal E):={}&
    \operatorname{rank}\!\begin{bmatrix}\mathcal O_{\mathcal E}^{k}\\B_{\mathfrak C}^{k}\end{bmatrix}
    -\operatorname{rank}(\mathcal O_{\mathcal E}^{k}).
\end{split}
\label{eq:rank_surplus}
\end{equation}
{Under the unrestricted affine-coordinate model of Theorem~\ref{thm:global_exclusion}, the target is not disclosed at prefix $k$ exactly when $\Delta_{\mathfrak C}^k(\mathcal E)>0$.}

\begin{proposition}[Monotonicity]
\label{prop:monotone}
Assume that $B_{\mathfrak C}^{k}$ {and the full semantic lifting $H_\chi^k$ in the same initial coordinates and release schedule are} fixed for the protection patterns being compared. Let $\mathcal E_1\subseteq\mathcal E_2$. For every prefix $k$,
\begin{align}
    \operatorname{row}(\mathcal O_{\mathcal E_2}^{k})&\subseteq\operatorname{row}(\mathcal O_{\mathcal E_1}^{k}),\notag\\
    \mathcal N_{\mathcal E_1}^{k}&\subseteq\mathcal N_{\mathcal E_2}^{k}.
\end{align}
{Thus, if the target is not disclosed at prefix $k$ for $\mathcal E_1$, it is also not disclosed at that prefix for $\mathcal E_2$.}
\end{proposition}

\begin{proof}
Adding confidentiality removes public rows. Hence the public row space can only shrink and the kernel of the public observation matrix can only grow. The last claim follows from the subspace inclusion.
\end{proof}

{Fixed targets, coordinates, admissible sets, and deadlines give identical disclosure tests for equal public row spaces. At a fixed pattern, repeated-operation checks retain all pre-attack observations. With fixed autonomous finite-dimensional dynamics and output rows, and no fresh unknown inputs, Cayley--Hamilton gives eventual row-space stabilization. New disturbances, targets, or schedules require renewed full-history checks.}

\subsection{{Pathwise feasibility and realization}}

{Given disclosure, implementation depends on the action map. We test fixed-history sequences, then give a sufficient affine-policy condition across histories.}

\begin{proposition}[{Pathwise feasibility}]
\label{prop:pathwise}
Fix $(\mathfrak C,\mathcal E)$ and a terminal reduced public history $\bar h^T$ with nonempty consistency set, and choose $\chi_\star\in\mathcal X_{\mathcal E}^{T}(\bar h^T)$. {If $B_{\mathfrak C}^{0}\mathcal N_{\mathcal E}^{0}=\{0\}$, set}
{\begin{equation}
 \mathcal A_0(\bar h^0;\chi_\star)
 =\{a_0:\mathcal R_{\mathfrak C,\mathcal E}^{0}a_0=B_{\mathfrak C}^{0}\chi_\star+c_{\mathfrak C,\mathcal E}^{0}\};
\end{equation}}
{otherwise set $\mathcal A_0=\emptyset$. For $k\ge1$,} define
\begin{align}
\mathcal A_k(\bar h^k;\chi_\star):=\{a^k:\;&a^{k-1}\in\mathcal A_{k-1}(\bar h^{k-1};\chi_\star),\notag\\
&\mathcal R_{\mathfrak C,\mathcal E}^{k}a^k=B_{\mathfrak C}^{k}\chi_\star{+c_{\mathfrak C,\mathcal E}^k}\},
\end{align}
when $B_{\mathfrak C}^{k}\mathcal N_{\mathcal E}^{k}=\{0\}$, and set $\mathcal A_k(\bar h^k;\chi_\star)=\emptyset$ otherwise. {A terminal sequence whose prefixes match every corresponding prefix class exists if and only if $\mathcal A_T(\bar h^T;\chi_\star)\ne\emptyset$.} A terminal sequence $a^{0:T}\in\mathcal A_T(\bar h^T;\chi_\star)$ is $\rho$-harmful over the terminal ambiguity directions exactly when
\begin{equation}
    \operatorname{dist}\!\left(\mathcal Z_{\mathfrak C,\mathcal E}^{T}a^{0:T}+L_{\mathfrak C}^{T}\chi_\star,
    L_{\mathfrak C}^{T}\mathcal N_{\mathcal E}^{T}\right)\ge\rho.
    \label{eq:terminal_distance}
\end{equation}
\end{proposition}

\begin{proof}
{The terminal representative lies in every earlier class by prefix compatibility. If $B_{\mathfrak C}^j\mathcal N_{\mathcal E}^j=\{0\}$, matching its target matches the entire class. The recursion retains exactly the compatible feasible prefixes. The terminal impact set is $\mathcal Z_{\mathfrak C,\mathcal E}^T a^{0:T}+L_{\mathfrak C}^T\chi_\star+L_{\mathfrak C}^T\mathcal N_{\mathcal E}^T$. Its ambiguity image is a subspace, hence equals its negative, so minimizing the norm gives \eqref{eq:terminal_distance}.}
\end{proof}

\begin{proposition}[Affine realization]
\label{prop:suff}
For fixed $(\mathfrak C,\mathcal E)$ and a prefix $k$ at which the exact equation \eqref{eq:stealth_consistency_prefix} is imposed, suppose $B_{\mathfrak C}^{k}=F^k\mathcal O_{\mathcal E}^{k}$ for some $F^k$. Let
$a^k=M^k\bar h^k+m^k$ define a causal affine map {whose rows use only observations released before each decision, with coefficients that are compatible truncations when several prefixes are checked,} satisfying
\begin{equation}
    \mathcal R_{\mathfrak C,\mathcal E}^{k}M^k=F^k,
    \qquad
    \mathcal R_{\mathfrak C,\mathcal E}^{k}m^k={c_{\mathfrak C,\mathcal E}^k}-F^k\gamma_{\mathcal E}^{k}.
\end{equation}
{This event-wise lower-block-triangular map implements the exact prefix equations.}
\end{proposition}

\begin{proof}
Substituting $\bar h^k=\mathcal O_{\mathcal E}^{k}\chi_0+\gamma_{\mathcal E}^{k}$ into $a^k=M^k\bar h^k+m^k$ gives $\mathcal R_{\mathfrak C,\mathcal E}^{k}a^k=F^k\mathcal O_{\mathcal E}^{k}\chi_0{+c_{\mathfrak C,\mathcal E}^k}=B_{\mathfrak C}^{k}\chi_0{+c_{\mathfrak C,\mathcal E}^k}$.
\end{proof}

{A zero action-to-defect map $\mathcal R_{\mathfrak C,\mathcal E}^k$ cannot implement a nonzero target, even when disclosed.}

\begin{lemma}[{Residual-null impact}]
\label{lem:surface}
For fixed $(\mathfrak C,\mathcal E)$, if $B_{\mathfrak C}^{T}=0${, $c_{\mathfrak C,\mathcal E}^{T}=0$,} and the attack-dependent terminal impact is $\mathcal Z_{\mathfrak C,\mathcal E}^{T}a^{0:T}$, then a nonzero-impact exact residual-null direction exists precisely when $\operatorname{ker}\mathcal R_{\mathfrak C,\mathcal E}^{T}\nsubseteq \operatorname{ker}\mathcal Z_{\mathfrak C,\mathcal E}^{T}$.
\end{lemma}

\begin{proof}
The exact equations reduce to $a^{0:T}\in\operatorname{ker}\mathcal R_{\mathfrak C,\mathcal E}^{T}$, and nonzero impact is $\mathcal Z_{\mathfrak C,\mathcal E}^{T}a^{0:T}\neq0$.

{Such a direction can be fixed in advance without reconstructing an unknown target.}
\end{proof}

\section{Robust and Cost-Aware Synthesis}
\label{sec:robust}

{Exact disclosure tests identify nonuniqueness but not its scale. Quantitative ambiguity bounds uniform matching error; realizability remains subject to the action map and causal-policy constraints.}

\subsection{Robust ambiguity certificates}

Fix $(\mathfrak C,\mathcal E)$ and a reduced public prefix $\bar h^k$ with nonempty consistency set, and choose $\chi_\star\in\mathcal X_{\mathcal E}^{k}(\bar h^k)$. Represent a certified ambiguity ball by
\begin{equation}
    \chi_0=\chi_\star+V^k w,
    \qquad w\in\mathbb{R}^{n_{w,k}},\quad \|w\|_2\le\beta_k,
    \label{eq:bounded_ambiguity}
\end{equation}
where $\beta_k\ge0$, {$n_{w,k}$ is the ambiguity-coordinate dimension, and the shape matrix $V^k\in\mathbb R^{n_\chi\times n_{w,k}}$ satisfies} $\operatorname{im} V^k\subseteq\mathcal N_{\mathcal E}^{k}$. {The ball is a certified inner model for matching-error lower bounds.} Define
\begin{equation}
    g_\psi^k(a^k):=\mathcal R_{\mathfrak C,\mathcal E}^{k}a^k-B_{\mathfrak C}^{k}\chi_\star{-c_{\mathfrak C,\mathcal E}^k},
    \qquad S_\psi^k:=B_{\mathfrak C}^{k}V^k.
\end{equation}
For a threshold $\tau\ge0$, the robust threshold condition is
\begin{equation}
    \sup_{\|w\|_2\le\beta_k}\|g_\psi^k(a^k)-S_\psi^k w\|_2\le\tau.
    \label{eq:robust_threshold}
\end{equation}

\begin{corollary}[{Matching-error lower bound}]
\label{cor:robust_radius}
For every choice of the public-information attack prefix $a^k$,
\begin{equation}
    \sup_{\|w\|_2\le\beta_k}\|g_\psi^k(a^k)-S_\psi^k w\|_2
    \ge \beta_k\sigma_{\max}(S_\psi^k).
\end{equation}
Consequently, if $\beta_k\sigma_{\max}(S_\psi^k)>\tau$, {no fixed public-history attack prefix meets tolerance $\tau$ on every point of the certified inner set}.
\end{corollary}

\begin{proof}
{The zero-radius or zero-map case is immediate. Otherwise let $v$ be a unit right singular vector for $\sigma_{\max}(S_\psi^k)$ and set $w_\star=\beta_kv$. The triangle inequality gives $\max\{\|g-S_\psi^kw_\star\|,\|g+S_\psi^kw_\star\|\}\ge\|S_\psi^kw_\star\|$, where $g=g_\psi^k(a^k)$. Both points belong to the ball, proving the bound.}
\end{proof}

{For a prior $\mathcal X_0=\{\chi:A_0\chi\le b_0\}$, with $m_{\rm pri}$ inequalities, $A_0\in\mathbb R^{m_{\rm pri}\times n_\chi}$, and $b_0\in\mathbb R^{m_{\rm pri}}$, let $A_{0,i}$ be row $i$ of $A_0$ and $b_{0,i}$ component $i$ of $b_0$. Choose $\chi_\star\in\mathcal X_0\cap\mathcal X_{\mathcal E}^k(\bar h^k)$. The shape matrix $V^k$ in \eqref{eq:bounded_ambiguity} gives an inner set whenever}
{\begin{equation}
 0\le\beta_k\le\min_{i:\|A_{0,i}V^k\|>0}
 \frac{b_{0,i}-A_{0,i}\chi_\star}{\|A_{0,i}V^k\|}.\label{eq:inner_radius}
\end{equation}}
{Zero-denominator rows retain their prior inequality; an empty minimum is $+\infty$, permitting any finite radius. Rowwise maximization proves inclusion. State units and shape determine this lower bound, which need not equal the optimal worst-case matching error.}

The robust threshold condition admits a linear matrix inequality (LMI) test.
\begin{theorem}[LMI check for a fixed prefix]
\label{thm:lmi_threshold}
If $\beta_k>0$, fix $a^k$. Then \eqref{eq:robust_threshold} holds for the ball model \eqref{eq:bounded_ambiguity} if and only if there exists $\lambda_k\ge0$ such that
\begin{equation}
\begin{bmatrix}
\tau^2-\lambda_k\beta_k^2 & 0 & g_\psi^k(a^k)^\top\\
0 & \lambda_k I & -(S_\psi^k)^\top\\
 g_\psi^k(a^k) & -S_\psi^k & I
\end{bmatrix}\succeq0.
\label{eq:lmi_threshold}
\end{equation}
If $\beta_k=0$, the condition reduces to $\|g_\psi^k(a^k)\|_2\le\tau$.
\end{theorem}

\begin{proof}
{For $\beta_k>0$, $w=0$ strictly satisfies the ball inequality. The lossless S-lemma} \citep[Sec.~2.6.3]{Boyd1994} {therefore applies to the quadratic implication in \eqref{eq:robust_threshold}; the Schur complement of the identity block gives \eqref{eq:lmi_threshold}.}
\end{proof}

{Fix $a^{0:T}$ and a terminal representative $\chi_\star\in\mathcal X_{\mathcal E}^T(\bar h^T)$ with shape $V^T$ and radius $\beta_T$. The impact test certifies this ball; it covers a prior-restricted class only if the ball contains that class.} With $q_z:=\mathcal Z_{\mathfrak C,\mathcal E}^{T}a^{0:T}+L_{\mathfrak C}^{T}\chi_\star$ and $S_z:=L_{\mathfrak C}^{T}V^T$, the condition $\|q_z+S_z w\|_2\ge\rho$ for all $\|w\|_2\le\beta_T$ {has, for $\beta_T>0$, the following equivalent S-lemma check:} there exists $\mu_z\ge0$ such that
\begin{equation}
\begin{bmatrix}
S_z^\top S_z+\mu_z I&S_z^\top q_z\\
q_z^\top S_z&q_z^\top q_z-\rho^2-\mu_z\beta_T^2
\end{bmatrix}\succeq0,
\label{eq:lmi_terminal_impact}
\end{equation}
while for $\beta_T=0$ the check reduces to $\|q_z\|_2\ge\rho$.

{For bounded disturbances, let $\theta=\operatorname{col}(\chi_0,\nu)\in\mathbb R^{n_\theta}$, where $\nu$ is a finite unknown-disturbance history. Observations and targets are $O_\theta\theta+\gamma_\theta$ and $B_\theta\theta+c_\theta$. Prior/support inequalities and the observation equality define the feasible set; use \eqref{eq:inner_radius} with a feasible center and directions in $\ker O_\theta$. Earlier observations have zero future-noise columns. Gaussian regions quantify probabilistic coverage; deterministic guarantees use bounded support. Model mismatch requires separate analysis.}

{For conditioning, set $B=B_{\mathfrak C}^k$, $O=\mathcal O_{\mathcal E}^k$, and $\tilde h=O\chi_0+e$, the reduced observation after removing its known offset, with error $e$. Given $\|\chi_0\|\le R_\chi$ and known $R_\chi\ge0$, any compatible reconstruction matrix $F$ satisfies}
{\begin{equation}
 \|B\chi_0-F\tilde h\|
 \le R_\chi\|B-FO\|+\|F\|\|e\|.\label{eq:conditioning_bound}
\end{equation}}
{When $B=FO$, the upper bound reduces to $\|F\|\|e\|$.}

\subsection{Minimal public witnesses}

{For minimum-cost design, we return from quantitative evaluation to the exact disclosure criterion. Fix the semantic model and target maps as in Proposition~\ref{prop:monotone}. Let $\mathcal I$ be a finite index set, define $\mathfrak F=\{\mathfrak C_i:i\in\mathcal I\}$, write $B_i^k=B_{\mathfrak C_i}^k$, and let each nonempty $\mathcal K_i\subseteq\{0,\ldots,T\}$ contain family $i$'s required prefixes. Assume that, for every $i\in\mathcal I$, there exists $k\in\mathcal K_i$ such that $B_i^k\ne0$. Homogeneous target-free families use a separate direction test such as Lemma~\ref{lem:surface}; known-only targets with $B_i^k=0$ and $c_{\mathfrak C_i,\mathcal E}^k\ne0$ remain realization problems.}

{For $W\subseteq\mathcal S$, let $\mathcal O_{\rm pub}^k(W)$ be the observation matrix when exactly $W$ is public, so $\mathcal O_{\mathcal E}^{k}=\mathcal O_{\rm pub}^k(\mathcal S\setminus\mathcal E)$.} {Set $\Delta_i^k(W)=\Delta_{\mathfrak C_i}^k(\mathcal S\setminus W)$; $W$ reveals family $i$ when these surpluses vanish for all $k\in\mathcal K_i$.} Let $\operatorname{Min}_{\subseteq}$ denote inclusion-minimal elements and define
\begin{align}
\mathcal W_i:=\operatorname{Min}_{\subseteq}\Big\{W\subseteq\mathcal S:\;&
\operatorname{row}(B_i^k)\subseteq\operatorname{row}(\mathcal O_{\rm pub}^k(W)),\notag\\
&\forall k\in\mathcal K_i\Big\}.
\label{eq:witness_def}
\end{align}
{Elements of $\mathcal W_i$ are minimal public row-span witnesses for family $i$. If $\mathcal W_i=\emptyset$, even full public access fails at a required prefix, so the family needs no hitting constraint.}

\begin{theorem}[Hitting-set synthesis]
\label{thm:hitting}
A pattern $\mathcal E$ gives the witness-based disclosure-exclusion certificate for all families in $\mathfrak F$ precisely when $\mathcal E\cap W\neq\emptyset$ {for every} $W\in\bigcup_{i\in\mathcal I}\mathcal W_i$.
Let $\kappa_j\ge0$ be channel costs and let $\delta_j\in\{0,1\}$ indicate $j\in\mathcal E$. The minimum-cost certificate is
\begin{align}
    \min_{\delta_j\in\{0,1\}}\quad &\sum_{j\in\mathcal S}\kappa_j\delta_j\notag\\
    \text{s.t.}\quad &\sum_{j\in W}\delta_j\ge1,
    \quad \forall W\in\bigcup_{i\in\mathcal I}\mathcal W_i.
    \label{eq:hitting_set}
\end{align}
\end{theorem}

\begin{proof}
{An unhit witness remains public and reveals all required targets for its family. Conversely, any public set revealing a family contains an inclusion-minimal revealing subset, since $\mathcal S$ is finite. Hitting every witness therefore ensures that, for each family, at least one required target is not disclosed. The objective is exactly the cost of the selected protected rows.}
\end{proof}

{We specialize implicit hitting-set optimization \citep{Chandrasekaran2011} using a rank-based oracle over required prefixes. The master is \eqref{eq:hitting_set} with stored witness cuts and admissible binary choices. Start without cuts. Solve the master and test its public set. For each revealed family, test each current public channel once, deleting it only if all required containments persist. Add the remaining minimal witness as a cut. Repeat until no family is revealed or the master is infeasible.}

\begin{proposition}[{Witness generation}]
\label{prop:witness_algorithm}
{With exact rank decisions and globally optimal master solves, the procedure terminates with a minimum-cost disclosure-exclusion certificate, or establishes infeasibility under the allowed protection choices.}
\end{proposition}
\begin{proof}
{Once a deletion destroys disclosure, further deletions cannot restore it; one pass therefore gives a minimal witness. Its valid cut excludes the current candidate. Finitely many candidates imply termination. At success, the master optimizer is feasible for the full problem and attains its lower bound, proving optimality. An infeasible master with valid cuts proves full infeasibility.}
\end{proof}
{Each witness-reduction pass uses at most $p_s|\mathcal K_i|$ containment tests, excluding initial family checks and master solves. A dense $m\times n$ factorization costs $O(mn\min(m,n))$. Witness and iteration counts can be exponential. At interruption, a protection pattern verified against every family provides an upper bound; the restricted master supplies a lower bound.}
\subsection{{Grouped protection}}

{Let $\mathcal G$ index groups with rows $S_\ell\subseteq\mathcal S$, costs $\kappa_\ell\ge0$, and binary choices $\delta_\ell\in\{0,1\}$. Groups can represent packets, branch states, or log blocks. Replace the objective in \eqref{eq:hitting_set} by $\sum_{\ell\in\mathcal G}\kappa_\ell\delta_\ell$ and use}
{\begin{equation}
 \sum_{\ell:S_\ell\cap W\ne\emptyset}\delta_\ell\ge1,
 \qquad W\in\bigcup_{i\in\mathcal I}\mathcal W_i.\label{eq:group_hitting}
\end{equation}}
The selected confidential set is $\mathcal E=\bigcup_{\ell:\delta_\ell=1}S_\ell$. {Group implications can enforce joint protection of a branch state and its command contribution.}

{With existing protection $\mathcal E_0$, constraints apply to its union with new choices, and the objective charges only additional rows or groups.}

\Needspace{8\baselineskip}
\section{Illustrations}
\label{sec:illustrations}

\subsection{Command leakage example}

{For $x_0\in\mathbb R^2$, set $y_0=x_0=\operatorname{col}(y_{1,0},y_{2,0})$ and $\chi_0=x_0$. The command, target, and semantic vector are}
\begin{align}
 u_0&=-y_{1,0}+y_{2,0},\\
 B_{\rm ex}&:=\begin{bmatrix}1&0\end{bmatrix},\qquad B_{\rm ex}x_0=y_{1,0},\\
 s_0&=\operatorname{col}(y_{1,0},y_{2,0},u_0),
\end{align}
with rows $[1\;0]$, $[0\;1]$, and $[-1\;1]$. Let $\Delta_{\rm ex}^{0}(\mathcal E)$ denote the rank surplus in \eqref{eq:rank_surplus} {at the post-command stage $(0,u)$} of this one-prefix family. {Labels $y_1,y_2,u$ identify semantic coordinates $1,2,3$, respectively.} Table~\ref{tab:numerical} evaluates several confidentiality patterns.
\begin{table}[hbp]
\caption{{Post-command disclosure in the two-state example.}}
\label{tab:numerical}
\centering\footnotesize
\begin{tabular}{@{}p{0.23\columnwidth}p{0.25\columnwidth}p{0.24\columnwidth}@{}}
\toprule
Protected $\mathcal E$ & Public rows & $\Delta_{\rm ex}^{0}(\mathcal E)$\\
\midrule
$\emptyset$ & $y_1,y_2,u$ & $0$\\
$\{y_1\}$ & $y_2,u$ & $0$\\
$\{y_1,u\}$ & $y_2$ & $1$\\
$\{y_1,y_2\}$ & $u$ & $1$\\
$\{y_1,y_2,u\}$ & none & $1$\\
\bottomrule
\end{tabular}
\end{table}

{For the pattern $\mathcal E=\{y_1\}$, the information flow is}
\begin{equation*}
{
\substack{y_{1,0}\text{ protected}\\ y_{2,0}\text{ public}}
\xrightarrow{\ u_0\ \text{released}\ }
\substack{(y_{2,0},u_0)\text{ public}\\ y_{1,0}=y_{2,0}-u_0}.
}
\end{equation*}
{Thus the target is reconstructed only after command release, not from the information available at the preceding sensor decision.}

{Protecting $y_1$ and $u$ leaves ambiguity $\operatorname{span}\{(1,0)^\top\}$, on which $B_{\rm ex}$ is nonzero; the target is undisclosed (Table~\ref{tab:numerical}).}

The inclusion-minimal public witnesses are $W_1=\{y_1\}$ {and} $W_2=\{y_2,u\}$.
With costs $\kappa_{y_1}=3$, $\kappa_{y_2}=1$, and $\kappa_u=4$, the minimum-cost {disclosure-exclusion certificate} is {$\mathcal E_{\rm ex}^\star=\{y_1,y_2\}$}, with cost $4$, compared with full confidentiality cost $8$.

\subsection{Observer-based FDI lifting}

{\emph{Information and write sets.} For $x_k\in\mathbb R^{n_x}$, $u_k\in\mathbb R^{m_u}$, and $p_y$ measurements, let $A,B_u,C$ have compatible sizes. Define writable and public sets $\mathcal A_y,\mathcal P_y(\mathcal E)\subseteq\{1,\ldots,p_y\}$. The fixed map $E_{\mathcal A_y}\in\mathbb R^{p_y\times m_y}$ injects $a_k^y\in\mathbb R^{m_y}$ into writable channels; $m_y$ is the sensor-attack dimension. Across patterns, $\mathcal A_y$ and $E_{\mathcal A_y}$ stay fixed; public rows indexed by $\mathcal P_y(\mathcal E)$ enter $\mathcal O_{\mathcal E}^k$.}

{\emph{Observer equations.} The sensor-only model uses gain $L\in\mathbb R^{n_x\times p_y}$, predictor $\hat x_k\in\mathbb R^{n_x}$, and received measurement $\tilde y_k$:}
\begin{align}
 x_{k+1}&=Ax_k+B_uu_k,\quad y_k=Cx_k,\notag\\
 \tilde y_k&=y_k+E_{\mathcal A_y}a_k^y,\quad r_k=\tilde y_k-C\hat x_k,\notag\\
 \hat x_{k+1}&=A\hat x_k+B_uu_k+L(\tilde y_k-C\hat x_k).
\end{align}
Let the estimation error be $\varepsilon_k=x_k-\hat x_k$. Then
\begin{align}
    \varepsilon_{k+1}&=(A-LC)\varepsilon_k-L E_{\mathcal A_y}a_k^y,\notag\\
    r_k&=C\varepsilon_k+E_{\mathcal A_y}a_k^y.
    \label{eq:fdi_error}
\end{align}
For $\chi_0=\operatorname{col}(x_0,\hat x_0)$, the initial error is
$\varepsilon_0=[I\;-I]\chi_0$. Let $a^{y,k}:=\operatorname{col}(a_0^y,\ldots,a_k^y)$ and $r^k:=\operatorname{col}(r_0,\ldots,r_k)$. Stacking \eqref{eq:fdi_error} gives, for known lifted maps $\mathcal T_{a,\mathcal A_y}^{k}$ and $\mathcal O_\varepsilon^k$ and known offset $\eta_{\rm fdi}^k$,
\begin{equation}
    r^k=\mathcal T_{a,\mathcal A_y}^{k}a^{y,k}+\mathcal O_\varepsilon^k[I\;-I]\chi_0+\eta_{\rm fdi}^k,
    \label{eq:fdi_lifting}
\end{equation}
where $\mathcal T_{a,\mathcal A_y}^{k}$ is the lower block-Toeplitz map {from injections on the fixed writable set} to residuals, and $\mathcal O_\varepsilon^k$ is the lifted error-to-residual matrix. {Here $\eta_{\rm fdi}^k=0$; a known affine residual offset can be retained. Actual cancellation $r^k=0$ uses} \eqref{eq:stealth_consistency_prefix} with
\begin{equation}
    \mathcal R_{{\rm fdi},\mathcal E}^{k}=\mathcal T_{a,\mathcal A_y}^{k},
    \qquad B_{{\rm fdi}}^k=-\mathcal O_\varepsilon^k[I\;-I]{,\quad c_{{\rm fdi},\mathcal E}^k=-\eta_{\rm fdi}^k}.
\end{equation}
{The matrix $\mathcal O_{\mathcal E}^k$ contains every declared public row, so the test concerns determination of $B_{\rm fdi}^k\chi_0$, including command or log leakage.}

\subsection{{Replay and covert templates with detector-state augmentation}}

{For a fixed affine replay schedule with decision vector $a_{\rm rep}^k$, window map $\mathcal R_{{\rm rep},\mathcal E}^k$, and required window $Y_{\rm cur}^k\chi_0+\eta_{\rm cur}^k$, where $\eta_{\rm cur}^k$ is known, the defect is $\psi_{\rm rep}^k=\mathcal R_{{\rm rep},\mathcal E}^k a_{\rm rep}^k-Y_{\rm cur}^k\chi_0-\eta_{\rm cur}^k$; hence $B_{\rm rep}^k=Y_{\rm cur}^k$ and $c_{{\rm rep},\mathcal E}^k=\eta_{\rm cur}^k$. Adversary-unknown stored data enter the initial coordinate, while known records enter inputs or offsets.}

{At fixed prefix $k$, let $a_u^k=\operatorname{col}(a_0^u,\ldots,a_k^u)$, $a_y^k=a^{y,k}$, and let $Q_{\rm cov}$ permute chronological $a^k$ into $\operatorname{col}(a_u^k,a_y^k)$. With known maps $\Phi_\chi^k,\Phi_u^k,\Phi_y^k$ and offset $\eta_{\rm cov}^k$, set $\varrho_{\rm cov}^k=\Phi_\chi^k\chi_0+\Phi_u^k a_u^k+\Phi_y^k a_y^k+\eta_{\rm cov}^k$ and $\psi_{\rm cov}^k:=-\varrho_{\rm cov}^k$. Matching the generic defect coefficients gives}
{\begin{equation*}
 \mathcal R_{{\rm cov},\mathcal E}^k=-[\Phi_u^k\ \Phi_y^k]Q_{\rm cov},\quad B_{\rm cov}^k=\Phi_\chi^k,\quad c_{{\rm cov},\mathcal E}^k=\eta_{\rm cov}^k.
\end{equation*}}
{Causality uses chronological order; private detector coordinates add target-map columns and additional target equations add rows.}

\subsection{{Multi-prefix closed-loop validation}}
\label{sec:dynamic}
{This example evaluates release timing, accumulated observations, protection cost, noisy target matching, and residual-preserving impact.}
{Let $q_1,q_2$ be normalized displacements of two masses, with dots denoting continuous-time derivatives. The synthetic plant has state $x=\operatorname{col}(q_1,q_2,\dot q_1,\dot q_2)$ and matrices}
{\begin{equation}
 A_{\rm ct}=\begin{bmatrix}0&0&1&0\\0&0&0&1\\-2&1&-.4&.2\\1&-1&.2&-.2\end{bmatrix},\quad
 B_{\rm ct}=\begin{bmatrix}0&0\\0&0\\1&0\\0&1\end{bmatrix}.\label{eq:two_mass}
\end{equation}}
{Zero-order hold with interval $\Delta t=0.05$ gives $A,B_u$; $C=[I_2\ 0_{2\times2}]$. The discrete LQR weights $\operatorname{diag}(10,10,1,1)$ and $0.1I_2$ define $K_c\in\mathbb R^{2\times4}$. Let $Q_o=10^{-3}I_4$, $R_o=10^{-2}I_2$, and let $P_o$ be the stabilizing solution of}{\begin{equation*}
 P_o=AP_oA^\top+Q_o-AP_oC^\top(CP_oC^\top+R_o)^{-1}CP_oA^\top.
\end{equation*}}{These Riccati weights are observer-design parameters and are not simulation-noise covariances. Set $L_o=P_oC^\top(CP_oC^\top+R_o)^{-1}\in\mathbb R^{4\times2}$. The predictor $\hat x_k$ and corrected estimate $\hat x_k^+$ satisfy}
{\begin{align}
 y_k&=Cx_k+v_k,\quad r_k=y_k+a_k^y-C\hat x_k,\notag\\
 \hat x_k^+&=\hat x_k+L_or_k,\quad u_k=-K_c\hat x_k^+,\notag\\
 x_{k+1}&=Ax_k+B_u(u_k+a_k^u)+w_k,\notag\\
 \hat x_{k+1}&=A\hat x_k^++B_u u_k.\label{eq:dynamic_loop}
\end{align}}
{Process and measurement noises are $w_k\in\mathbb R^4$ and $v_k\in\mathbb R^2$; $a_k^y,a_k^u\in\mathbb R^2$ are sensor and actuator injections. The semantic vector $s_k=\operatorname{col}(y_k,\hat x_k,u_k)\in\mathbb R^8$ has two measurement, four predictor, and two command coordinates, with costs $(3,3,1,1,1,1,4,4)$. Measurements and logs precede sensor injection; commands follow correction. Release times, write permissions, and state-independent metadata are fixed across patterns.}

{For $\chi_k=\operatorname{col}(x_k,\hat x_k)$ and the local matrix $M=I_4-L_oC$, the noiseless state and action maps are}
{\begin{align}
 A_{\rm cl}&=\begin{bmatrix}A-B_uK_cL_oC&-B_uK_cM\\(A-B_uK_c)L_oC&(A-B_uK_c)M\end{bmatrix},\notag\\
 E_a&=\begin{bmatrix}-B_uK_cL_o&B_u\\(A-B_uK_c)L_o&0\end{bmatrix}\in\mathbb R^{8\times4}.\label{eq:dynamic_matrices}
\end{align}}
{With $T=40$, injections apply at $0{:}39$ and $a_{40}=0_4$ is a dummy entry. Define $a_{\rm app}=\operatorname{col}(a_0^y,a_0^u,\ldots,a_{39}^y,a_{39}^u)\in\mathbb R^{160}$ and let $U_k\in\mathbb R^{4\times160}$ select sample $k$. The action-to-state map $P_k\in\mathbb R^{8\times160}$ satisfies $P_0=0$ and $P_{k+1}=A_{\rm cl}P_k+E_aU_k$. Thus $P_{40}a_{\rm app}$ is the injection contribution to $\chi_{40}$; its first four entries affect $x_{40}$.}

{Set $C_0=\operatorname{diag}(C,I_4)$, $C_u=-K_c[L_oC\ M]$, and $C_r=[C\ -C]$. Define the joint unknown vector}
{\begin{equation}
 \theta=\operatorname{col}(\chi_0,w_0,\ldots,w_{39},v_0,\ldots,v_{39})\in\mathbb R^{248}.
 \label{eq:noise_vector}
\end{equation}}
{Let $\mathsf W_k\in\mathbb R^{4\times248}$ and $\mathsf V_k\in\mathbb R^{2\times248}$ select $w_k,v_k$, respectively, and let $E_y$ be the first two columns of $E_a$. The unknown-state map $X_k\in\mathbb R^{8\times248}$ gives $\chi_k=X_k\theta+P_ka_{\rm app}$ and satisfies}
{\begin{equation}\begin{split}
 X_0&=[I_8\ 0_{8\times240}],\\
 X_{k+1}&=A_{\rm cl}X_k+E_y\mathsf V_k+[I_4\ 0_{4\times4}]^\top\mathsf W_k.
\end{split}\label{eq:joint_lifting}\end{equation}}
{Measurement/log unknown and action maps are $C_0X_k+[I_2\ 0_{2\times4}]^\top\mathsf V_k$ and $C_0P_k$; command maps are $C_uX_k-K_cL_o\mathsf V_k$ and $C_uP_k+[-K_cL_o\ 0]U_k$. Released public rows define $O_{\theta,k}$ and $G_k^{\rm num}$, with $\bar h^{k,y}=h^{k,y}-G_k^{\rm num}a_{\rm app}=O_{\theta,k}\theta$; only past actions contribute. The residual target and action maps are}
{\begin{equation}
 B_{\theta,k}=-C_rX_k-\mathsf V_k,\quad
 R_k^{\rm num}=C_rP_k+[I_2\ 0]U_k.\label{eq:residual_rows}
\end{equation}}
{For the residual-cancellation family $\mathfrak C_s$ starting at sample $s$, the cancellation-row stack is empty before $s$, and injections vanish for $k<s$. For $k\ge s$, define $B_{\theta,s{:}k}:=\operatorname{col}(B_{\theta,s},\ldots,B_{\theta,k})$ and $R_{s{:}k}^{\rm num}:=\operatorname{col}(R_s^{\rm num},\ldots,R_k^{\rm num})$. The first eight columns of $B_{\theta,s{:}k}$ give noiseless $B_{\mathfrak C_s}^k$; future-noise columns of $B_{\theta,s{:}k}$ and future-action columns of $R_{s{:}k}^{\rm num}$ are zero.}

{Each initial coordinate is independently uniform on $[-.2,.2]$, and noise components are independent uniform variables on $[-\eta,\eta]$.}

{Let $\Delta_s(\mathcal E)$ denote the first sensor-decision rank surplus for cancellation over $s,\ldots,39$. Exhaustive search over 256 patterns gives minimum costs $1,7,14$ at $s=0,2,4$. A joint optimum is $\mathcal E_\star:=\{1,\ldots,7\}$ of cost $14$, versus $18$ for full confidentiality. For each matrix $Q$, rank uses threshold $\epsilon\max(1,\sigma_{\max}(Q))$; $\epsilon\in\{10^{-12},10^{-10},10^{-8}\}$ gives the same costs.}

{At each rank tolerance, ascending-index deletion with globally solved binary masters reproduces the three individual ($s=0,2,4$) and joint first-deadline optima. Joint synthesis over required sensor deadlines $\mathcal K_s=\{s,\ldots,39\}$ has the same cost $14$ and nine feasible patterns. These five problems yield $1,21,24,48,48$ distinct cuts, respectively. Exhaustive checks verify revealing, inclusion-minimal witnesses, cut validity, and matching master bounds under the numerical rank rule.}

{Numerical margins use zero history and center, $\epsilon=10^{-10}$ for kernel bases, and the finite upper-bound radius in \eqref{eq:inner_radius}; trivial kernels give zero margin. In Table~\ref{tab:dynamic_patterns}, $m_0:=\beta_4\sigma_{\max}(B_{\mathfrak C_4}^4V^4)$, with $V^4=.2N$ for an orthonormal public-kernel basis $N$ and zero-noise prior $[-.2,.2]^8$.}

\begin{table}[hbp]
\caption{{Protection costs, rank surpluses, and ambiguity margins.}}
\label{tab:dynamic_patterns}
\centering\footnotesize
{\begin{tabular}{@{}>{\raggedright\arraybackslash}p{.34\columnwidth}rrrrr@{}}\toprule
Pattern &Cost&$\Delta_0$&$\Delta_2$&$\Delta_4$&$m_0$\\\midrule
Public&0&0&0&0&0\\
Measurements protected&6&2&0&0&0\\
Measurements/logs protected&10&2&2&0&0\\
$\mathcal E_\star$&14&2&2&2&.03509\\
Full confidentiality&18&2&2&2&.07322\\\bottomrule
\end{tabular}}
\end{table}

{At $s=0$, including the unreleased command changes the Measurements protected surplus from 2 to 0.}

{Set $D_\eta=\operatorname{diag}(.2I_8,\eta I_{240})$. For $\eta>0$, let $N_\eta$ be an orthonormal basis of $\ker(O_{\theta,4}D_\eta)$. At $s=4$, shape $D_\eta N_\eta$ and the joint box support give Measurements protected margins $1.984\times10^{-5}$ and $1.982\times10^{-3}$ for $\eta=10^{-5}$ and $10^{-3}$, respectively.}

{For policy evaluation, let $\dagger$ denote the Moore--Penrose inverse and let $R_{k,<}$ retain the earlier-action columns of $R_k^{\rm num}$. For start sample $s$, the policy uses only reduced public history and known previous actions:}
{\begin{align}
 F_k&=(B_{\theta,k}D_\eta)(O_{\theta,k}D_\eta)^\dagger,\notag\\
 a_k^y&=F_k\bar h^{k,y}-R_{k,<}a_{<k,y},\quad k\ge s.\label{eq:numerical_policy}
\end{align}}
{In the sensor law, the past-action term is absent at $k=0$, vanishes at a delayed start $k=s>0$, and accounts for prior injections thereafter. The current-sensor block of $R_k^{\rm num}$ is $I_2$. Untruncated $F_k$ is the linear minimum-mean-square-error gain for the declared prior. Computation discards singular values $\le10^{-10}\max(1,\sigma_{\max}(O_{\theta,k}D_\eta))$; zero-width coordinates are deterministic. The common actuator bias $a_k^u=(.5,-.4)^\top$ from $s$ produces a nonzero bounded response.}

{Paired runs use identical initial states and noise; superscripts $a$ and $0$ denote attacked and attack-free trajectories. Let $\Pi_q=[I_2\ 0_{2\times2}]$ and $J_{z,k}:=\|\Pi_q(x_k^a-x_k^0)\|_2$. The terminal-position map is $[I_2\ 0_{2\times6}]P_{40}$. Define the target-matching, residual-preservation, and impact metrics by}
{\begin{align}
 J_{\rm abs}&=\max_{s\le k<40}\|r_k^a\|,&
 J_{\rm inc}&=\max_{s\le k<40}\|r_k^a-r_k^0\|,\notag\\
 J_z&:=J_{z,40}.\label{eq:paired_metrics}
\end{align}}
{For this policy, Public, Measurements protected, and Measurements/logs protected yield zero-noise event-causal cancellation at $s=4$. Table~\ref{tab:matching_rates} uses 200 shared draws per noise level for four policies and the paired attack-free reference. Fractions satisfying $\max_{4\le k<40}\|r_k\|\le0.02$ measure target matching, not calibrated detection.}

\begin{table}[hbp]
\caption{{Target-matching fractions for attacks starting at $s=4$.}}
\label{tab:matching_rates}
\centering\footnotesize
{\begin{tabular}{@{}lrrr@{}}\toprule
Policy/reference&$\eta=0$&$10^{-3}$&$10^{-2}$\\\midrule
No attack (paired)&0.045&0.035&0.000\\
Public&1.000&1.000&1.000\\
Measurements protected&1.000&1.000&0.015\\
$\mathcal E_\star$&0.675&0.105&0.000\\
Full confidentiality&0.045&0.035&0.000\\
\bottomrule\end{tabular}}
\end{table}

{Table~\ref{tab:representative_metrics} uses $s=4$, zero noise, $x_0=(.12,-.08,.05,.04)^\top$, and $\hat x_0=(-.02,.03,-.03,.02)^\top$. Panels (a) and (b) give $\|r_k^a\|_2$ and $J_{z,k}$, respectively. P/MP means Public/Measurements protected; Full conf. means Full confidentiality.}

\begin{table}[hbp]
\caption{{Selected noiseless residual and position-deviation samples.}}
\label{tab:representative_metrics}
\centering\scriptsize
{\begin{minipage}[t]{.48\columnwidth}
\centering\emph{(a) Residual}\par\smallskip
\resizebox{\linewidth}{!}{\begin{tabular}{@{}rccc@{}}\toprule
$k$&P/MP&$\mathcal E_\star$&Full conf.\\\midrule
4&$<10^{-15}$&.001298&.047638\\
6&$<10^{-15}$&.002098&.023299\\
12&$<10^{-15}$&$7.46\times10^{-11}$&.009080\\
39&$<10^{-15}$&$6.93\times10^{-15}$&.002793\\
\bottomrule\end{tabular}}
\end{minipage}\hfill
\begin{minipage}[t]{.48\columnwidth}
\centering\emph{(b) Position deviation}\par\smallskip
\resizebox{\linewidth}{!}{\begin{tabular}{@{}rccc@{}}\toprule
$k$&P/MP&$\mathcal E_\star$&Full conf.\\\midrule
4&0&0&0\\
12&.054033&.054225&.046270\\
24&.221934&.222060&.220055\\
32&.313694&.313502&.332056\\
40&.362409&.361950&.397357\\
\bottomrule\end{tabular}}
\end{minipage}}
\end{table}

{For P/MP, the full-horizon pair $(J_{\rm abs},J_{\rm inc})$ is $(<10^{-15},.047638)$. It is $(.002098,.048929)$ for $\mathcal E_\star$ and $(.047638,<10^{-15})$ for full confidentiality. Paired no attack has $(J_{\rm abs},J_{\rm inc},J_z)=(.047638,0,0)$.}

{Paired initial states and noise give $r_k^a-r_k^0=R_k^{\rm num}a_{\rm app}$ by \eqref{eq:residual_rows}. Full confidentiality has $F_k=0$ in \eqref{eq:numerical_policy}, preserving the attack-free residual to numerical precision with nonzero position deviation (Table~\ref{tab:representative_metrics}). This zero-target, zero-offset kernel direction illustrates Lemma~\ref{lem:surface}, separately from absolute-residual cancellation.}

{Under unchanged write permissions, a policy using no public information remains admissible by ignoring added observations. Table~\ref{tab:representative_metrics} compares specified policies rather than worst-case attainable impacts.}

\subsection{{Witness-search scaling}}
\label{sec:scaling}
{For the tested even $p$, use a connected graph with $p$ incidence rows, $n=\max(5,p/2)$ nodes, costs $1$--$9$, and up to three target pairs (two at $p=8$). Edge and target rows are $e_i^\top-e_j^\top$, where $e_i,e_j\in\mathbb R^n$ are the standard basis vectors of nodes $i,j$. Each pair forms a single-prefix family: disclosure equals public connectivity, yielding a structured weighted edge-multicut benchmark \citep{Chimani2024}.}
{Table~\ref{tab:scaling} reports three runs per $p$. Times include separation and master solves; the 8-s budget is checked between rounds. Cuts are witness constraints; ``Optimal/3'' counts proven-optimal runs.}

\begin{table}[hbp]
\caption{{Witness-search scaling on graph instances.}}
\label{tab:scaling}
\centering\footnotesize
{\begin{tabular}{@{}rrrr@{}}\toprule
$p$ & Time med./max. (s) & Median cuts & Optimal/3\\\midrule
8&0.013/0.027&6&3/3\\
12&0.020/0.021&15&3/3\\
16&0.031/0.032&24&3/3\\
24&0.055/0.068&27&3/3\\
40&0.174/0.304&42&3/3\\
64&3.099/8.053&137&2/3\\\bottomrule
\end{tabular}}
\end{table}

{All nine cases with $p=8,12,16$ match exhaustive search. The interrupted 64-row case has feasible upper cost $60$ and lower bound $36$, giving the relative gap $(60-36)/60=40\%$; reported times are hardware dependent.}

\section{Conclusion}
\label{sec:conclusion}

{Selective confidentiality depends on the transcript available at each deadline. For each included target-bearing family, witness-based protection leaves a required target undisclosed; certified inner sets lower-bound uniform matching error. Tested first-deadline costs are $1,7,14$ at $s=0,2,4$. The tested full-confidentiality policy at $s=4$ preserves paired residuals despite nonzero impact, separating disclosure, realization, and impact.}

\end{document}